\documentclass[runningheads]{llncs}

\usepackage[T1]{fontenc}

\usepackage{brad}

\usepackage{graphicx}
\usepackage{float}

\author{John C. Bowers\inst{1} \and Bradley McCoy\inst{1} \and Dema Nasrawt\inst{1} \and Aidan Pawlak \inst{1}}

\institute{Department of Computer Science, James Madison University \email{}
}

\authorrunning{Bowers et al.}
\title{Spanning Trees Minimizing Geometric  Indices}
\titlerunning{Geometric Indices}
\begin{document}

\maketitle

\begin{abstract}

A topological index assigns a number to an unweighted graph. Recently, Abu-Affash et al. developed a geometrically weighted analogue of the Wiener index. In this paper we extent this to two other indices: the Euclidean mean subtree length and the Euclidean Hosoya index. Given $n$ points $P\subset \R^d$, our goal is to find a spanning tree of $P$ that minimizes each index.  First, we show that when $P\subset \R$ the $x$-monotone path is a $2$-approximation to the Euclidean mean subtree length, and this factor is tight.  We show that for $P\subset \R^2$, deciding whether there exists a spanning tree with mean subtree length at most $\mu_0$ is NP-hard. For the Hosoya index, in any dimension, we show that the optimal star gives an approximation that depends on the ratio of the largest to smallest pairwise distance among the points of $P$. Finally, for $P\subset \R^2$, we show it is weakly NP-hard to decide whether a spanning tree has a Euclidean Hosoya index at most $Z_0$ and total Euclidean length at most $L_0$ for given bounds $Z_0$ and $L_0$.
\end{abstract}

\section{Introduction}

A \emph{topological index} is a function that assigns a number to a graph.
Three widely studied indices are the following.

\begin{itemize}
    \item The \emph{Wiener index}: the sum of the distances between all pairs of vertices \cite{graovac1991wiener,mohar1988compute,wiener1947structural,wu2000ptas,xu2014survey}.

    \item The \emph{mean subtree order}: the sum of the orders of all subtrees divided by the number of subtrees \cite{cambie2024decreasing,cambie2021maximum,jamison1984monotonicity,vince2010average,wagner2016local,wagner2019chemical}.
        \item The \emph{Hosoya index}: the number of matchings, that is, sets of pairwise non-adjacent edges, including the empty matching \cite{DengChen2008,hosoya_topological_1971,Ou2007,Ou2009,Wagner2007,WagnerGutman2010,YePanLiu2008}.
\end{itemize}

Topological indices are of interest to chemists because a chemical compound is often represented by a diagram that can be interpreted as a graph, and the value of an index frequently correlates with physicochemical properties of the
corresponding molecule \cite{wagner2019chemical}. 

The Wiener index is connected to problems outside chemical graph theory.
Two examples are the traveling repairman problem (also known as the minimum
latency problem), which seeks a route through a set of locations that
minimizes the total latency, or waiting time, summed over all
nodes \cite{Sitters2021}, and the problem of approximating the average stretch
factor of geometric spanners \cite{ChengKnauerLangermanSmid2012}.

The term \emph{topological} indicates that every edge is treated as having length one. Geometric versions
of these indices, in which the degrees of vertices are taken into account, have also
proven useful in chemical graph theory \cite{das2011geometric}. For instance,
Vuki\v{c}evi\'c and Furtula \cite{VukicevicFurtula2009} define the
geometric--arithmetic index as the sum, over all edges, of the ratio between
the geometric and arithmetic means of the degrees of the two endpoints, and
show that it improves on the predictive power of earlier indices for physical
and chemical properties of organic molecules.

Abu-Affash et al.\ \cite{abu-affash_geometric_2024} study the computational
complexity of a geometric analogue of the Wiener index. Given a set $P$ of
$n$ points in the plane, the goal is to find a spanning tree of $P$ that
minimizes the Wiener index. In $\R^2,$ they show that every minimizing tree is
non-crossing, they give a dynamic programming algorithm that solves the problem when the
points of $P$ are in convex position, and they prove that it is weakly
NP-hard to decide whether there is a spanning tree whose Wiener index is at
most $W_0$ and whose total Euclidean length is at most $L_0$.

\begin{figure}[h]
    \centering
    	\includegraphics[width=9cm]{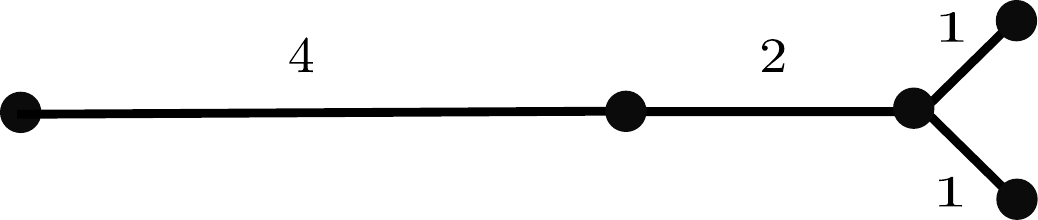}
	\caption{A tree $T$ with the indicated edge lengths. The Euclidean Wiener index is $(4+2+1+1)+(6+3+3+2)+(7+7)=36.$ The Euclidean mean subtree length is $[(0+0+0+0+0)+(4+2+1+1)+(6+3+3+2)+(7+7+4)+8]/[5+4+4+3+1]=\frac{48}{17}$. The Euclidean Hosoya index is $1+(4+2+1+1)+(4\cdot 1+4\cdot 1)=17.$}
\label{fig:simple-example}
\end{figure}

The mean subtree order measures the average size of a subtree in terms of its number of vertices, while the Hosoya index measures the total size of the matchings of a graph in terms of the number of edges they contain. When edges carry weights, it is natural to incorporate those weights into the notion of size for either invariant. The weighted Hosoya index has been studied by Cruz et al.\ \cite{cruz_hosoya_2022}, but to our
knowledge the analogous weighted mean subtree length has not previously been
considered. Figure~\ref{fig:simple-example} gives an example.

\paragraph{Our Results}
Our main contributions are the following.

\begin{enumerate}
    \item For points on a line, the $x$-monotone path is a tight $2$-approximation of the
    spanning tree of minimum mean subtree order.

    \item For point in $\R^2$, it is NP-hard to decide whether there is a
    spanning tree of Euclidean mean subtree length at most~$\mu_0$.

    \item In any dimension, the optimal star approximates the minimum Euclidean Hosoya index
    within a factor of $d_{\max}/d_{\min}$, where $d_{\max}$ and $d_{\min}$ are
    the largest and smallest pairwise distances among the points of $P$.

    \item For point sets in $\R^2$, it is weakly NP-hard to decide whether there is a spanning tree whose
    Euclidean Hosoya index is at most $Z_0$ and whose total Euclidean length is
    at most $L_0$.
\end{enumerate}

\paragraph{Related Work}

Beyond their use in chemistry, topological indices are of interest for their
combinatorial properties. One natural question is, for a fixed number of
vertices, which trees maximize and which minimize a given index. The star
minimizes and the path maximizes the Wiener index \cite{entringer1976distance}.
The path minimizes the mean subtree order \cite{jamison1984monotonicity};
determining the maximizer remains open and is conjectured to be a
caterpillar \cite{cambie2021maximum}. For the Hosoya index, the star is the
minimizer and the path is the maximizer \cite{prodinger1982fibonacci,wagner2010hosoya}.

Which numbers arise as the index of some tree has also been explored. For the
Wiener index, every positive integer other than $49$ 
exceptions is the Wiener index of some
tree \cite{lepovic1998collective,wagner2006class,wagnerwangyu2009molecular,wangyu2006wiener}.
For the Hosoya index, the star on $n$ vertices has index exactly $n$, so every
positive integer is realized. The mean subtree order need not be an integer, so
one instead considers the related quantity $N(T)$, the number of subtrees of a
tree $T$. Exactly $34$ positive integers fail to be $N(T)$ for any tree $T$,
and every other positive integer is realized \cite{czabarka2009inverse}.

\paragraph{Preliminaries}

Let $P\subset\R^d$ be a set of $n$ points, with arbitrary dimension $d$ unless otherwise stated. Let $G=(P,E)$ be the complete graph on $P$. For an edge $(p,q)\in E$, let $|pq|$ denote the Euclidean distance between $p$ and $q$.
For a spanning tree $T$ of $G$, let $E(T)$ denote its edge set, and for
$p,q\in P$ let $d_T(p,q)$ denote the total Euclidean length of the unique path between $p$ and $q$ in $T.$

The \emph{Euclidean length} of $T$ is
\[
L(T) \;=\; \sum_{(p, q) \in E(T)} |pq|.
\]
A \emph{star spanning tree} of $P$ is a spanning tree in which some point
$p_c \in P$, the \emph{center}, is adjacent to every other point of $P$. A
\emph{path spanning tree} of $P$ is a spanning tree that is a~path.

The \emph{Wiener index} of $T$ is the sum of the distance between
all unordered pairs of vertices
$$W(T)=\sum_{p\neq q}d_T(p,q).$$

A \emph{subtree} of $T$ is a connected subgraph of $T$. Since $T$ is a tree, a
subtree is determined by its vertex set, so we identify the two. For a subtree
$T'\subseteq T$, let $L(T')$ denote its Euclidean length. In particular a
single-vertex subtree has $L(T')=0$. By convention, the empty graph is
not regarded as a subtree of any~graph.

Let $N(T)$ denote the number of subtrees of $T$, and let $S(T)$ denote the sum
of the Euclidean lengths of all subtrees. The
\emph{Euclidean mean subtree length} of $T$ is
\[
\mu_E(T)=\frac{S(T)}{N(T)},
\]
that is, the average Euclidean length of a subtree of $T$. With unit edge lengths, a subtree on $k$ vertices has length $k-1$, so $\mu_E(T)$ equals the usual mean subtree order minus one.

\begin{figure}[t]
    \captionsetup[subfigure]{justification=centering}
    \centering
 
    \begin{subfigure}[t]{0.25\textwidth}
    	\includegraphics[width=\textwidth]{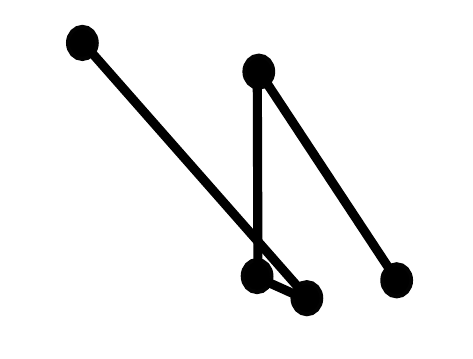}
	    \subcaption{}
    \label{fig:mean-cross}
    \end{subfigure}
   \hspace{1.5cm}
    \begin{subfigure}[t]{0.13\textwidth}
    	\includegraphics[width=\textwidth]{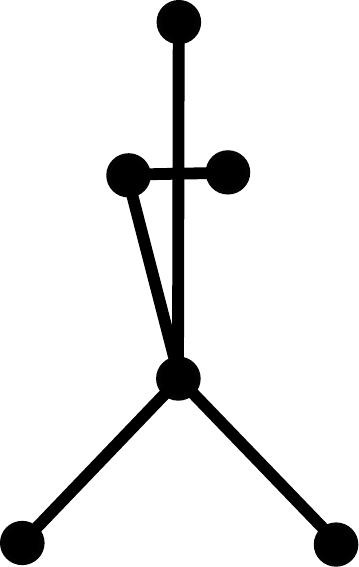}
	    \subcaption{}
    \label{fig:hosoya-cross}
    \end{subfigure}

	\caption{
	(\subref{fig:mean-cross}) For the set $\{(0,9),(8,0),(7,1),(7,7),(11,1)\}$ the tree minimizing the mean subtree length self intersects.
    (\subref{fig:hosoya-cross}) For the set $\{(0,0),(-1,-1),(1,-1),(0,2)(-\varepsilon,1),(\varepsilon,1)\}$ the tree minimizing the Euclidean Hosoya index self intersects for small $\varepsilon.$
	 }
\label{fig:crossings}
\end{figure}

 For a fixed edge $e=(p,q) \in E(T),$ removing $e$ decomposes $T$ into
 two components. Let $A_e$ denote the component containing $p$ and let $B_e$ denote the component containing $q.$ Let $N(A_e,p)$ denote the number of subtrees of $A_e$ containing $p$ and $N(B_e,q)$ denote the number of subtrees of $B_e$ containing $q.$
The Euclidean mean subtree length can be expressed edge by edge,
denote the probability that $e$ is contained in a uniformly random subtree as
$$\lambda_T(e)=\frac{N(A_e,p)N(B_e,q)}{N(T)}.$$
Summing each edge's length weighted by this probability recovers the mean,
$$\mu_E(T)=\sum_{e\in E(T)}\lambda_T(e)|e|.$$
In contrast to the Wiener index, in $\R^2,$ the spanning tree minimizing the mean subtree length might cross. See \figref{mean-cross} for an example.  

Next, we introduce the Hosoya index. A set of edges $M\subseteq E(G)$ is a
\emph{matching} of $G$ if no two edges of $M$ share a vertex, and a matching of
$k$ edges is a \emph{$k$-matching}. Let $m_k$ denote the number of
$k$-matchings, with the convention $m_0=1$ (the empty matching). The
\emph{unweighted Hosoya index} of a graph $G$ is
\[
Z(G):=\sum_{k\geq 0}m_k.
\]

Given a weight function $\omega:E(T)\rightarrow \R^+$, define the weight of a
matching to be the product of its edge weights, and let
\[
m\big((T;\omega),k\big):=\sum_{\substack{\xi\ \text{a }k\text{-matching}}}\ \prod_{e\in \xi}\omega(e),
\qquad m\big((T;\omega),0\big)=1,
\]
be the total weight of all $k$-matchings. The \emph{weighted Hosoya index} is
\[
Z_\omega(T):=\sum_{k\geq 0} m\big((T;\omega),k\big).
\]
Setting $\omega= 1$ recovers $Z(T)$.

Cruz et al.\ \cite{cruz_hosoya_2022} establish several properties of the
weighted Hosoya index, including its multiplicativity over connected
components: if $(G_1;\omega),\dots,(G_r;\omega)$ are the weighted connected
components of a weighted graph $(G;\omega)$, then
$Z_\omega(G)=\prod_{i=1}^{r} Z_\omega(G_i)$. 

Throughout the remainder of the paper our trees are embedded in $\R^d$, and
we write $\hosoya(T)$ for the \emph{Euclidean weighted Hosoya index} of $T$,
that is, $Z_\omega(T)$ with each edge weighted by its Euclidean length,
$\omega(e)=|e|$.  We note that the Euclidean weighted Hosoya index is not scale invariant.  Let $\mathcal{P}_t=\{0,t,2t,3t\}$ be four equally spaced collinear points. For $t<1$ the path is optimal and for $t>1$ a star is optimal. In $\R^2,$ the tree minimizing the Euclidean Hosoya index may also cross. See \figref{hosoya-cross} for an example.  

\section{Euclidean mean subtree length}
\label{sec:meansubtree}

In this section, we show that for point sets on a line, the $x$-monotone path is a
$2$-approximation of the spanning tree of minimum Euclidean mean subtree length. We also
prove that this factor is tight.
Finally, we show that for point sets in $\mathbb{R}^2$ it is NP-hard to decide
whether there exists a spanning tree of mean subtree length at most $\mu_0$.

Recall that $\mu_E(T)=\sum_{e\in E}\lambda_T(e)\,|e|$. The following lemma bounds
$\lambda_T(e)$ in terms of how balanced the two sides of $e$ are in~$T$. Here,
for a vertex set or tree $X$, we write $|X|$ for its number of vertices.

\begin{lemma}[Balance]\label{lem:balance}
Let $T$ be a spanning tree on $n$ vertices with an edge $e=(p,q)$, and let
$a=|A_e|$ and $b=|B_e|$ be the numbers of vertices on the two sides of $e$, so
$a+b=n$. Then
\[
\lambda_T(e)\;\geq\;\frac{ab}{n^2}\;\geq\;\frac{\min(a,b)}{2n}.
\]
\end{lemma}

\begin{proof}

Since $e$ is the only edge joining $A_e$ to $B_e$, a subtree either avoids $e$,
in which case it lies entirely in $A_e$ or entirely in $B_e$, or contains $e$,
in which case it is the union of a subtree of $A_e$ containing $p$ and a subtree
of $B_e$ containing $q$. Write $N(X,x)$ for the number of subtrees containing a given vertex $x$ in a tree $X$, this gives
$N(T)=N(A_e)+N(B_e)+N(A_e,p)\,N(B_e,q)$ and
\[
\lambda_T(e)=\frac{N(A_e,p)\,N(B_e,q)}{N(A_e)+N(B_e)+N(A_e,p)\,N(B_e,q)}.
\]

For any tree $X$ and vertex $x$, we show $N(X)\le |X|\,N(X,x)$.
Root $X$ at $x$. Every subtree has a unique vertex closest to $x$, its
\emph{top}. The subtrees with top $t$ are the subtrees of the branch
below $t$ that contain $t$, and there are at most $N(X,x)$ of them, since
enlarging that branch back up to $x$ only adds subtrees through $x$. Summing
over the $|X|$ possible tops gives $N(X)\le |X|\,N(X,x)$.

Applying this to $A_e$ and $B_e$ yields $N(A_e)\le a\,N(A_e,p)$ and
$N(B_e)\le b\,N(B_e,q)$. Substituting and dividing through by
$N(A_e,p)\,N(B_e,q)$,
\[
\lambda_T(e)\;\ge\;\frac{1}{\dfrac{a}{N(B_e,q)}+\dfrac{b}{N(A_e,p)}+1}.
\]   
Moreover $N(A_e,p)\ge a$ and $N(B_e,q)\ge b$, since for
$y\in A_e$ the paths from $p$ to $y$  are distinct subtrees containing $p$, and same for $B_e$.
 Therefore,
\[
\lambda_T(e)\;\ge\;\frac{1}{\dfrac{a}{b}+\dfrac{b}{a}+1}
=\frac{ab}{a^2+ab+b^2}=\frac{ab}{n^2-ab}\;\ge\;\frac{ab}{n^2}.
\]
Finally, whichever of $a,b$ is smaller, the other is at least $n/2$, so
\[
\frac{ab}{n^2}\;\ge\;\frac{\min(a,b)}{n}\cdot\frac12
=\frac{\min(a,b)}{2n},
\]
as desired.
\qed
\end{proof}

\subsection{Points on a Line and $x$-Monotone Paths}

We now show that, for points on a line, the $x$-monotone path approximates the tree of
minimum mean subtree length within a factor of two. We also show there is a point set on which the $x$-monotone
path has mean subtree length arbitrarily close to twice that of the optimal tree.

\begin{theorem}[2-Approximation]\label{thm:two}
For $P\subset\R^1$, the x-monotone path is a $2$-approximation of the spanning
tree of minimum mean subtree length.
\end{theorem}

\begin{figure}[h]
    \centering
    	\includegraphics[width=8cm]{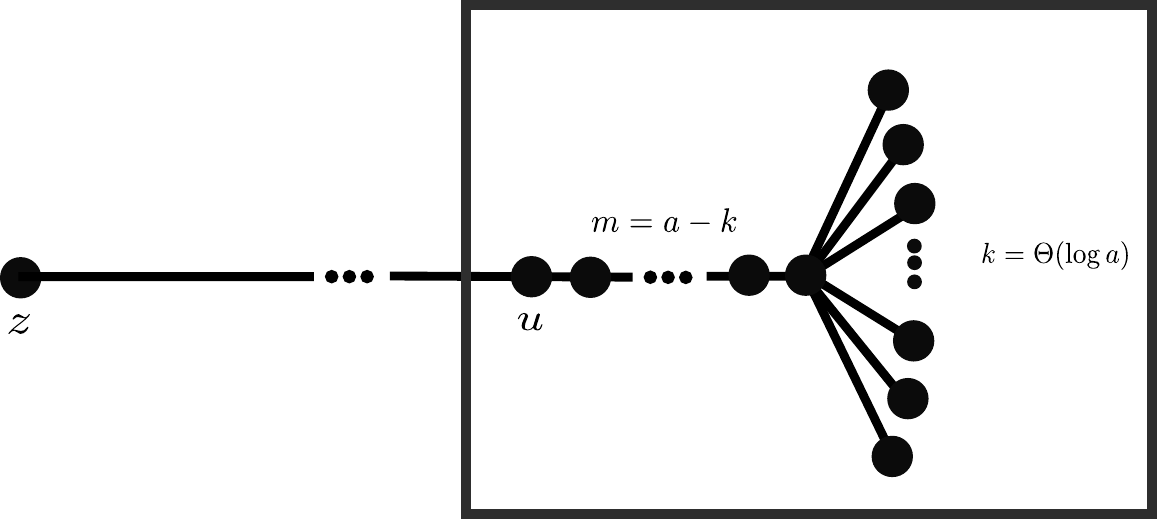}
	\caption{A chain-cluster-satellite-tree $T$. The point $z$ is the satellite and is `far' from the cluster. The points in the cluster, in the indicated square, are close together relative to $z.$  The cluster consists of a chain of $m=a-k$ vertices and $k$ leaves connected to a hub. As the number of points approaches infinity, any path has twice the Euclidean mean subtree length of $T.$}
\label{fig:chain-cluster-satellite}
\end{figure}

\begin{proof} 
For an edge $e$ of a tree $T$, let $a_e$ and $b_e=n-a_e$ be the numbers of
vertices on the two sides of $e$. The edge $e$ lies on the $a_eb_e$ paths joining a
vertex on one side to a vertex on the other, so the Euclidean Wiener index
may be written edge by edge as
\[
W_E(T)=\sum_{e}|e|\,a_eb_e .
\]
By \lemref{balance}, $\lambda_T(e)\ge
\frac{a_eb_e}{n^2}$ for every edge, so
\[
\mu_E(T)=\sum_e \lambda_T(e)\,|e|\;\ge\;\frac{1}{n^2}\sum_e|e|\,a_eb_e
=\frac{W_E(T)}{n^2}.
\]

A subtree of the $x$-monotone path $\mathcal{P}$ is a
subpath, determined by its two endpoints. There are $\binom{n}{2}$ subpaths on
distinct endpoints and $n$ single vertices, for $N(\mathcal{P})=\frac{n(n+1)}{2}$ subtrees in total. The single edge of $\mathcal{P}$ separating its two sides into $a_e$ and $b_e$
vertices is contained in exactly $a_eb_e$ subpaths, so
\[
\mu_E(\mathcal{P})=\sum_e\lambda_{\mathcal{P}}(e)\,|e|
=\frac{2}{n(n+1)}\sum_e|e|\,a_eb_e=\frac{2\,W_E(\mathcal{P})}{n(n+1)}.
\]

For collinear points the triangle inequality gives $d_T(u,v)\ge|x_u-x_v|$ for
every pair and every tree $T$, with equality for the $x$-monotone path. Thus
$\mathcal{P}$ minimizes the Euclidean Wiener index and
$W_E(\mathcal{P})\le W_E(T)$ for all $T$. Taking $T$ to be the minimizer of $\mu_E$,
\[
\frac{\mu_E(\mathcal{P})}{\mu_E(T)}
\;\le\;\frac{2W_E(\mathcal{P})/\big(n(n+1)\big)}{W_E(T)/n^2}
=\frac{2n}{\,n+1\,}\cdot\frac{W_E(\mathcal{P})}{W_E(T)}
\;\le\;\frac{2n}{n+1}\;<\;2 ,
\]
hence $\mu_E(\mathcal{P})\le 2\,\mu_E(T)$.
\qed
\end{proof}
Next, we show that the approximation ratio of two is tight. We exhibit a point set on which the $x$-monotone path has mean subtree length
arbitrarily close to twice that of the optimal tree. Let $P$ consist of a
cluster of points contained in a ball of radius $r$ together with a single
satellite point at distance $D$ from the cluster, where $r\ll D$; see
\figref{chain-cluster-satellite}. Write $A$ for the cluster, so $|A|=a=n-1$, and
let $e$ be the edge joining the satellite vertex $z$ to $A$.

For any spanning tree $T$ of $P$, every intra-cluster edge has length at most
$2r$, while $e$ has length about $D$. Since $r\ll D$, the intra-cluster
contribution is negligible and
\[
\mu_E(T)=D\,\lambda_T(e)+\sum_{e^*\ \text{intra-cluster}}\lambda_T(e^*)\,|e^*|
\;\approx\; D\,\lambda_T(e).
\]
Thus, up to lower-order terms, minimizing the mean subtree length amounts to
minimizing the single coefficient $\lambda_T(e)$.

Note that $z$ must be a leaf in any optimal tree. If $z$ had degree at
least two, then two edges would span the distance $D$, each contributing about
$D$ to $\mu_E$, and the tree could not be a minimizer.

Consider the $x$-monotone spanning path $\mathcal{P}$. Since $z$ is a leaf it sits at one end, and a subpath
contains the edge incident to $z$ exactly when it includes $z$ and includes at least one more
vertex, so $a=n-1$ of the subpaths contain $e$. The path has
$\binom{n}{2}+n=\frac{n(n+1)}{2}$ subtrees in total, and
\[
\lambda_{\mathcal{P}}(e)=\frac{a}{n(n+1)/2}=\frac{2a}{n(n+1)}=\frac{2a}{n^2+n}
\;\sim\;\frac{2}{a}\qquad(a\to\infty).
\]

We now show that the \emph{broom} $B$ of \figref{chain-cluster-satellite}
has $\lambda_B(e)=\tfrac1a$. The broom is a chain of $m=a-k$ vertices
with $k$ leaves attached on the right, and $z$ joined on the left by $e$. Counting the subtrees of the cluster that contain $z$,
and the subtrees of the whole broom, gives
\begin{equation}\label{eqn:oneoverm}
\lambda_B(e)=\frac{(m-1)+2^k}{m2^k+\binom{m}{2}+(m-1)+2^k+1}.
\end{equation}

Choose $k$ so that $2^k\approx m^2$. The numerator of \eqnref{oneoverm} is then
$\sim 2^k$, since $2^k\gg m-1$. In the denominator the term $m2^k\approx m^3$
exceeds every other term so the denominator is $\sim m2^k$. Hence
$\lambda_B(e)\sim \dfrac{2^k}{m2^k}=\dfrac1m$.

With $2^k\approx m^2$ we have $k\approx 2\log_2 m\le 2\log_2 a$, so  $k=O(\log a)$  and
\[
m=a-k=a-O(\log a)=a\,(1+o(1)),
\]
the logarithmic term being negligible against $a$.
Therefore
$\lambda_B(e)\sim \tfrac1m\sim\tfrac1a$, and
\[
\frac{\mu_E(\mathcal{P})}{\mu_E(B)}\;\approx\;
\frac{D\,\lambda_{\mathcal{P}}(e)}{D\,\lambda_B(e)}\;\sim\;
\frac{2/a}{1/a}\;=\;2 .
\]
Thus, as $n\to\infty$, every path has Euclidean mean subtree length approaching
twice that of $B$, which proves the claimed $(2-\varepsilon)$ lower bound
and \thmref{two} is a tight approximation.

\subsection{Mean Subtree Hardness in $\R^2$}
We next show that the following decision problem is NP-hard.

\medskip
\noindent Min-EMSL: Given a set $P$ of points in $\R^2$ and a bound
$\mu_0$, decide whether $P$ has a spanning tree $T$ with $\mu_E(T)\le \mu_0$.
\medskip

\begin{theorem}\label{thm:nphard}
Min-EMSL is NP-hard.
\end{theorem}

\begin{figure}[t]
    \captionsetup[subfigure]{justification=centering}
    \centering
       \begin{subfigure}[t]{0.3\textwidth}
    	\includegraphics[width=\textwidth]{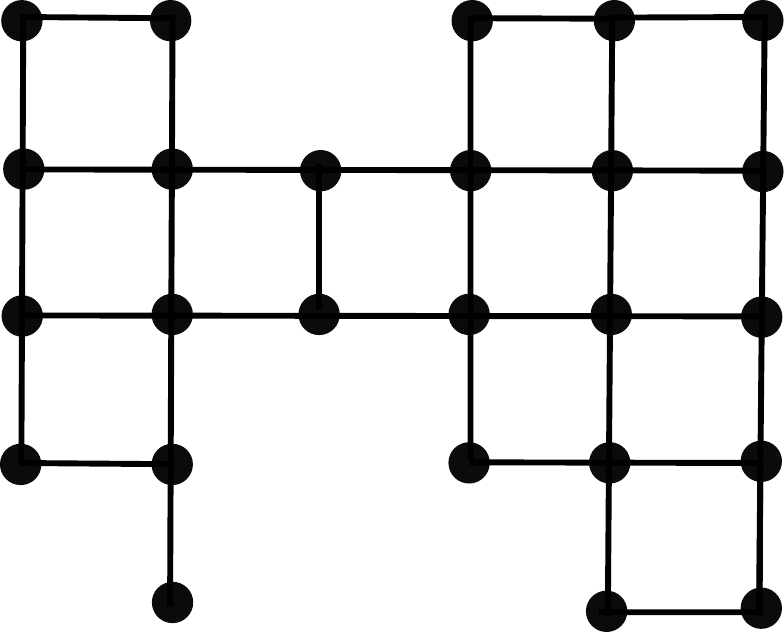}
	    \subcaption{}
    \label{fig:grid-graph}
    \end{subfigure}
        \hspace{1.5cm}
    \begin{subfigure}[t]{0.3\textwidth}
    	\includegraphics[width=\textwidth]{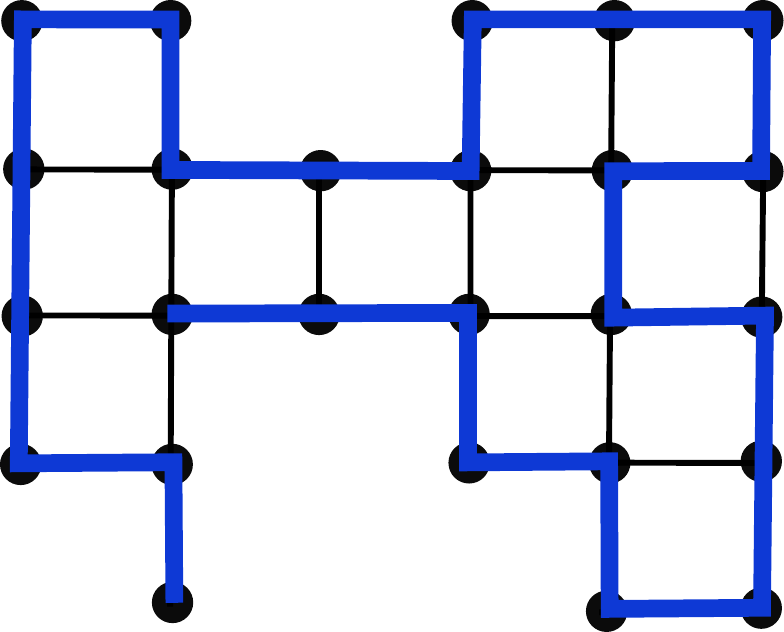}
	    \subcaption{}
    \label{fig:grid-graph-path}
    \end{subfigure}

	\caption{(\subref{fig:grid-graph}) A grid graph.
	(\subref{fig:grid-graph-path}) A Hamiltonian path in the grid graph.
	 }
\label{fig:grid-graph-total}
\end{figure}

\begin{proof}
We reduce from Hamiltonian Path in Grid Graphs, which is
NP-complete \cite{gridgraphs}. See \figref{grid-graph-total} for an example.
Given a grid graph $G=(V,E)$, let $P=V$, $n=|V|$, and
$\mu_0=\frac{n-1}{3}$. Since $P$ is a set of grid points, every
edge of the complete graph on $P$ has length at least one, and the edges of
length exactly one are precisely the edges of $G$.

We use a result of Jamison on the unweighted mean subtree order
\cite{Jamison1983}. Let $\E|S|=\frac{1}{N(T)}\sum_{S}|S|$ be the expected number
of vertices of a uniformly random subtree. Jamison showed that
$\E|S|\ge\frac{n+2}{3}$ for every tree $T$ on $n$ vertices, with equality if and
only if $T$ is a path. When every edge has length one, the length of a subtree
equals its number of edges, so $\mu_E(T)=\E|S|-1$.

Suppose $G$ has a Hamiltonian path $H$. Then $H$ is a
spanning tree of $P$ all of whose edges have length one, so by Jamison's
equality case
\[
\mu_E(H)=\frac{n+2}{3}-1=\frac{n-1}{3}=\mu_0 .
\]

Suppose $G$ has no Hamiltonian path, and let $T$ be any spanning tree of $P$. We show $\mu_E(T)>\mu_0$. If every edge of $T$
had length one and $T$ were a path, then $T$ would use only edges of $G$ and
hence be a Hamiltonian path of $G$, which is excluded. So, either $T$ has an edge
of length greater than one, or $T$ has all unit edges but is not a path.

\noindent    \emph{Case I:} Suppose $T$ contains a non-unit edge. Then there exists an edge $e^*$ with length greater than or equal to $\sqrt{2}.$ We have $|e^*|\lambda_T(e^*)\geq \lambda_T(e^*)+(\sqrt{2}-1)\lambda_T(e^*).$ Since every edge has length at least one 

    $$\mu_E(T)=\sum_e\lambda_T(e)|e|\geq \sum_e\lambda_T(e)+(\sqrt{2}-1)\lambda_T(e^*).$$
    Jamison's path result and \lemref{balance}, give
    $$\sum_e\lambda_T(e)+(\sqrt{2}-1)\lambda_T(e^*)\geq \frac{n-1}{3}+\frac{(\sqrt{2}-1)(n-1)}{n^2}>\mu_0.$$

 \noindent   \emph{Case II:} Suppose $T$ has all unit edges, but is not a path. 
Here $\mu_E(T)=\E|S|-1$, and by Jamison's equality case $\E|S|>\frac{n+2}{3}$. Moreover $\E|S|=\frac{\sum_S|S|}{N(T)}$ is a rational number
the difference
\[
\E|S|-\frac{n+2}{3}
=\frac{3\sum_S|S|-(n+2)N(T)}{3N(T)}=\frac{k}{3N(T)},
\]
is non-zero, for some integer $k\geq1$  Therefore
\[
\mu_E(T)=\frac{n-1}{3}+\frac{k}{3N(T)}
\;>\;
\mu_0.
\]
In both cases, $\mu_E(T)>\mu_0$, so $P$ has a spanning tree meeting the bound
$\mu_0$ if and only if $G$ has a Hamiltonian path. Both $\mu_0$ and $P$ are
computable in polynomial time, Min-EMSL is NP-hard.
\qed
\end{proof}

\section{Hosoya Index}

In this section, we approximate the spanning tree that minimizes the Euclidean Hosoya index by the ratio of the maximum pairwise distance to the minimum pairwise distance. We then show
it is weakly NP-hard to decide whether there is a spanning tree whose Euclidean Hosoya index is at
most $Z_0$ and whose total Euclidean length is at most $L_0.$ Finally, we show it is NP-hard to compute the Hamiltonian path that minimizes the Hosoya index.

\subsection{Distance Ratio Sensitive Approximation}

Let $S_{c^*}$ denote the star with minimum Euclidean Hosoya index and let $d_{\max}$ and $d_{\min}$ denote the maximum and minimum pairwise distance between points in $P$, respectively. Define the \emph{aspect ratio} of $P$ to be $\Delta(P)=d_{\max}/d_{\min}.$

\begin{theorem}[Distance Ratio Approximation]\label{thm:hosoyaapprox}
Let $P\subset\R^d$ be a point set, for any $d\ge 1$, with minimum weight star $S_{c^*}$ and let $T_{OPT}$ denote the spanning tree that minimizes the Euclidean Hosoya index, then 
$$\hosoya(S_{c^*})\leq \Delta(P) \hosoya(T_{OPT}).$$
\end{theorem}

\begin{proof}
    For the star, the Hosoya index is one more than the Euclidean length and each edge length is less than or equal to the maximum pairwise distance, so $\hosoya(S_{c^*})=1+L(S_{c^*})\leq 1+(n-1)d_{\max}.$
    On the other hand, every spanning tree has $n-1$ edges, each of length at least the minimum pairwise distance, so
    $\hosoya(T_{OPT})\geq 1 + (n-1)d_{\min}.$
    Combining these two facts and using $d_{\min}\leq d_{\max}$ gives,
    $$\frac{\hosoya(S_{c^*})}{\hosoya(T_{OPT})}\leq \frac{1+(n-1)d_{\max}}{1+(n-1)d_{\min}}\leq \frac{d_{\max}}{d_{\min}}=\Delta(P).$$
\qed
\end{proof}

\subsection{Hardness in $\R^2$}

The \emph{Euclidean Hosoya Index Tree Problem} is the following decision problem. Given a set $P$ of points in $\R^2$, a cost $Z_0$, and a length budget $L_0$, decide whether there exists a spanning tree $T$ of $P$ with $\hosoya(T)\leq Z_0$ and $L(T)\leq L_0$.

\begin{theorem}\label{thm:hardHosoya}
    The Euclidean Hosoya Index Tree Problem is weakly NP-hard.
\end{theorem}

We reduce from \textsc{Partition}, which is weakly NP-hard \cite{GareyJohnson1979}. An instance consists of $m$ positive integers $a_1,\ldots,a_m$ with $\sum_i a_i=2A$, and the question is whether there is an index set $S\subseteq\{1,\ldots,m\}$ with $\sigma_S:=\sum_{i\in S}a_i=A$.

Define the rational, polynomial-bit-size quantities
$$\tau =\frac{1}{2^8A^2m},\hspace{1cm} \eta=\frac{\tau}{2^8Am},\hspace{1cm} D=\frac{2^{20}m^3A^3}{\tau \eta}=2^{44}A^8m^6.$$

\begin{figure}[h]
    \centering
    	\includegraphics[width=6cm]{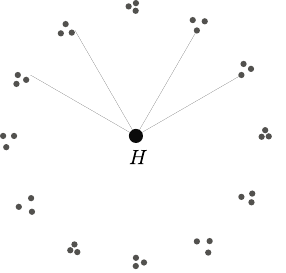}
	\caption{A point set for $m=12.$}
\label{fig:pointz}
\end{figure}

A partition instance is encoded as a point set in $\R^2$ by first placing a hub point $H$ at the origin. For each $i$, place $\alpha_i$ at distance $D$ from $H$ in direction $2\pi i/m$, and place $z_i$ on the same ray at distance $\tau a_i$ beyond $\alpha_i$. Place $v_i$ so that $|\alpha_iv_i|=(\tau+\eta)a_i$ and $|z_iv_i|=\tau a_i$; since $(\tau+\eta)a_i\leq 2\tau a_i=|\alpha_iz_i|+|z_iv_i|$, the two circles meet in two points, and we take the one counterclockwise from the ray. See \figref{pointz}.

We next bound the distance between the distinct gadgets. Let $\Gamma_i=\{\alpha_i,z_i,v_i\}$ denote gadget $i$. Each $\Gamma_i$ lies in the ball $B(\alpha_i,\rho_i)$ with $\rho_i=(\tau+\eta)a_i$. Let $\rho=\max_i\rho_i\leq 2\tau A<1$ and $D_1=2D\sin(\pi/m)$. 

\begin{lemma}\label{lem:separated}
For all $i\neq j$, let $d=|i-j|$ then,
$\dist{\Gamma_i,\Gamma_j}\geq 2D\sin(\pi d/m)-2\rho\geq \tfrac12 D_1$ and
    $\dist{H,\Gamma_i}\geq D-\rho\geq \tfrac12 D_1$.

\end{lemma}

\begin{proof}
The points $\alpha_i,\alpha_j$ lie on the circle of radius $D$ about $H$ at central angle $2\pi d/m$, so $|\alpha_i\alpha_j|$ is the chord $2D\sin(\pi d/m)$. Over $d\in\{1,\ldots,m-1\}$ this is minimized at $d=1$ (or $d=m-1$), giving $D_1$.

The gadgets $\Gamma_i$ and $\Gamma_j$ lie in their balls $B(\alpha_i,\rho_i),$ $B(\alpha_j,\rho_j)$, and $\dist{\Gamma_i,\Gamma_j}\geq|\alpha_i\alpha_j|-\rho_i-\rho_j\geq 2D\sin(\pi d/m)-2\rho\geq D_1-2\rho$. Since $\sin(\pi/m)\geq 2/m$ for $m\geq 2$, we have $D_1\geq 4D/m$ and $2\rho\leq 4\tau A=\frac{1}{2^6Am}$ by definition. So
$$\frac{2\rho}{D_1}\leq \frac{1/(2^6Am)}{4D/m}< \frac{1}{2}$$ and $\dist{\Gamma_i,\Gamma_j}\geq  \tfrac12 D_1.$

 Every point of $\Gamma_i$ is within $\rho$ of $\alpha_i$, and $|H\alpha_i|=D$, so $\dist{H,\Gamma_i}\geq D-\rho\geq D/2\geq D\sin(\pi/m)=D_1/2$.
\qed
\end{proof}

\begin{figure}[t]
    \captionsetup[subfigure]{justification=centering}
    \centering
       \begin{subfigure}[t]{0.31\textwidth}
    	\includegraphics[width=\textwidth]{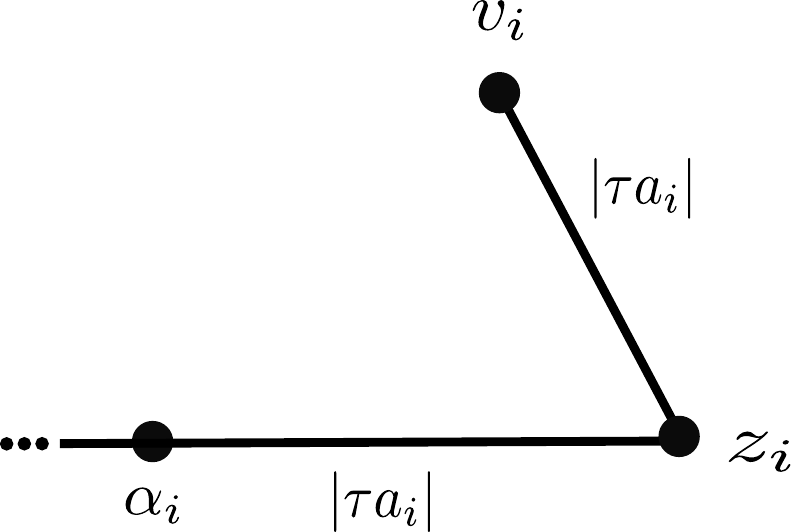}
	    \subcaption{True}
    \label{fig:true}
    \end{subfigure}
        \hspace{.1cm}
    \begin{subfigure}[t]{0.31\textwidth}
    	\includegraphics[width=\textwidth]{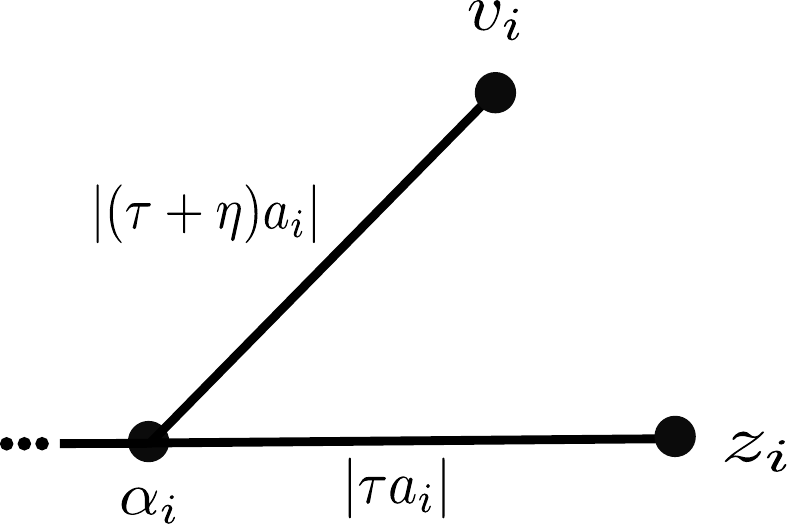}
	    \subcaption{False}
    \label{fig:false}
    \end{subfigure}
   \hspace{.1cm}
    \begin{subfigure}[t]{0.31\textwidth}
    	\includegraphics[width=\textwidth]{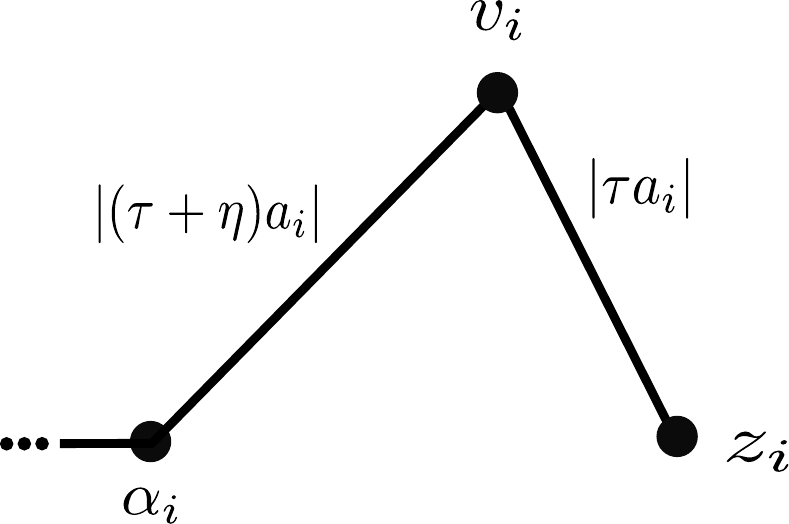}
	    \subcaption{Hybrid}
    \label{fig:hybrid}
    \end{subfigure}

	\caption{(\subref{fig:true}) A true path with small length.
	(\subref{fig:false}) A false branch with fewer matchings.
    (\subref{fig:hybrid}) A hybrid path.
	 }
\label{fig:configs}
\end{figure}

Given a partition instance and $S\subseteq\{1,\ldots,m\}$, we define the \emph{induced tree} $T(S)$ to consist of the edges $H\alpha_i$ for all $i$, together with, inside each gadget,
    \begin{itemize}
        \item the path $\{\alpha_iz_i,\, z_iv_i\}$, of internal length $2\tau a_i$, if $i\in S$;
        \item the star $\{\alpha_iz_i,\, \alpha_iv_i\}$, of internal length $(2\tau+\eta)a_i$, if $i\notin S$.
    \end{itemize}
See \figref{configs}. Since $\sum_i a_i=2A$, the total Euclidean length is
 \begin{equation}\label{eqn:subtreelength}
    L(T(S))=mD+4\tau A +\eta\,(2A-\sigma_S).
\end{equation}

Call a spanning tree $T$ a \emph{hub tree} if it contains the edges $H\alpha_i$ for all $i$, each of length $D$, and all its remaining edges lie inside gadgets. For a hub tree, let $A_i$ be the weighted Hosoya index of the two edges inside gadget $i$, and let $B_i$ be the same sum restricted to matchings avoiding $\alpha_i$. The three spanning trees of $\{\alpha_i,z_i,v_i\}$ give
    \begin{itemize}
        \item True $\{\alpha_iz_i,\,z_iv_i\}$: $A_i=1+2\tau a_i$, $B_i=1+\tau a_i$;
        \item False $\{\alpha_iz_i,\,\alpha_iv_i\}$: $A_i=1+(2\tau+\eta)a_i$, $B_i=1$;
        \item Hybrid $\{\alpha_iv_i,\,v_iz_i\}$: $A_i=1+(2\tau+\eta)a_i$, $B_i=1+\tau a_i$.
    \end{itemize}
The edges $H\alpha_i$ pairwise share $H$, so a matching uses at most one of them, and if it uses $H\alpha_j$, its part inside gadget $j$ must avoid $\alpha_j$. Hence, for hub trees,
\begin{equation}\label{eqn:ABHosoya}
        \hosoya(T)=\prod_{i=1}^mA_i+D\sum_{j=1}^mB_j\prod_{i\neq j}A_i.
\end{equation}
Let $S_B=\{i:B_i=1+\tau a_i\}$, the set of true and hybrid gadgets, and $\sigma_B=\sum_{i\in S_B}a_i$. The next lemma shows that, up to an error, $\hosoya(T)$ depends on the configurations only through $\sigma_B$, the total weight of the gadgets whose pendant edge avoids $\alpha_i$.

\begin{lemma}[Error Bound]\label{lem:errorbound}
For every hub tree, with $\Aprod=\prod_{i=1}^m(1+2\tau a_i)$ and $\sigma_B$ as defined above,
$$\bigl|\hosoya(T)-\Aprod\,[1+D(m-4\tau A+\tau\sigma_B)]\bigr|\leq \Aprod D\frac{\tau}{6}.$$
\end{lemma}

\begin{proof}

Throughout we use $\tau A^2=\frac{1}{2^8m}$, $\eta Am=\frac{\tau}{2^8}$ and $m\geq 2$. In particular 

\begin{equation}\label{eqn:parameter-bounds}
    \eta\leq\tau/2^9\text{ and }2\eta A\leq 1.
\end{equation}

 We first show that, for some $E$ with $0\leq E\leq 4\eta A$, 
\begin{equation}\label{eqn:ABhosoyaupdate}
   \hosoya(T)=\Aprod(1+E)\left(1+D\sum_{j=1}^m\frac{B_j}{A_j}\right).
\end{equation}

Since every $A_i\geq 1$, we may rewrite \eqnref{ABHosoya} as
$$\prod_iA_i+D\sum_jB_j\frac{\prod_i A_i}{A_j}=\prod_i A_i\left(1+D\sum_j\frac{B_j}{A_j}\right).$$
If every gadget is true then $\prod_iA_i=\Aprod$, a false or hybrid gadget contributes $1+(2\tau+\eta)a_i$ instead of $1+2\tau a_i$, so $\Aprod$ is the smallest possible value of $\prod_iA_i$. Let $F$ be the set of false and hybrid gadgets and define $E$ by
$$1+E=\frac{\prod_iA_i}{\Aprod}=\prod_{i\in F}\frac{1+(2\tau+\eta)a_i}{1+2\tau a_i}=\prod_{i\in F}\left(1+\frac{\eta a_i}{1+2\tau a_i}\right)\geq 1,$$
so $E\geq 0$. 
 For the upper bound on $E,$ since $1+x\leq e^x$ and we have
$$1+E=\frac{\prod_iA_i}{\Aprod}\leq\prod_{i\in F}\left(1+\eta a_i\right)\leq \prod_i e^{\eta a_i}=e^{\eta\sum_ia_i}=e^{2\eta A}$$
since $\sum_ia_i=2A.$
  Also, $\eta$ is chosen small enough so that $2\eta A \leq 1$ and $e^x-1\leq 2x$ on $[0,1]$ and 
  $$E\leq 4\eta A$$ and \eqnref{ABhosoyaupdate} is established.

Next, we express $\sum_{j=1}^m\frac{B_j}{A_j}$ in terms of the gadget configurations. For each $j$ let
$$\ell_j=\begin{cases}1-\tau a_j, & j\in S_B,\\ 1-2\tau a_j, & j\notin S_B,\end{cases}
\qquad\text{so that}\qquad \Lambda:=\sum_{j=1}^m\ell_j=m-4\tau A+\tau\sigma_B,$$
since $\sum_ja_j=2A$. Computing $\dfrac{B_j}{A_j}-\ell_j$ for each configuration gives

 \begin{itemize}
        \item True: $\ell_j=1-\tau a_j$, \hspace{.4cm}$\dfrac{B_j}{A_j}-\ell_j=\dfrac{2\tau^2a_j^2}{A_j}$,
        \item False: $\ell_j=1-2\tau a_j$, \hspace{.4cm}$\dfrac{B_j}{A_j}-\ell_j=\dfrac{-\eta a_j+2\tau(2\tau+\eta)a_j^2}{A_j}$,
        \item Hybrid: $\ell_j=1-\tau a_j$, \hspace{.4cm}$\dfrac{B_j}{A_j}-\ell_j=\dfrac{-\eta a_j+\tau(2\tau+\eta)a_j^2}{A_j}$.
    \end{itemize}

Since  $\eta\leq\tau/2^9$, we have $2\tau(2\tau+\eta)\leq 4.01\tau^2.$ In every case $A_j\geq 1$ and $\bigl|B_j/A_j-\ell_j\bigr|\leq \eta a_j+4.01\tau^2a_j^2$. Summing over $j$ and using $\sum_ja_j=2A$ and $\sum_ja_j^2\leq\bigl(\sum_ja_j\bigr)^2=4A^2$,
\begin{equation}\label{eqn:error-bound}
\sum_{j=1}^m\frac{B_j}{A_j}=\Lambda+R, \qquad |R|\leq 2\eta A+16.04\,\tau^2A^2\leq 2\eta A+20\tau^2A^2.
\end{equation}

By \eqnref{ABhosoyaupdate} and \eqnref{error-bound},
$$\hosoya(T)-\Aprod(1+D\Lambda)=\Aprod\Bigl(DR+E\Bigl(1+D\sum_j\frac{B_j}{A_j}\Bigr)\Bigr).$$
Since $B_j\leq A_j$ for every $j$, $1+D\sum_jB_j/A_j\leq 1+Dm\leq 2Dm$, because $D\geq 1$ and $m\geq 2$. With $E\leq 4\eta A$ and $2\eta A\leq \eta Am$, we have
$$\bigl|\hosoya(T)-\Aprod(1+D\Lambda)\bigr|\leq \Aprod\bigl(D(20\tau^2A^2+2\eta A)+8\eta ADm\bigr)\leq \Aprod D\left(20\tau^2A^2+9\eta Am\right).$$
Finally, substituting $\tau A^2=\frac{1}{2^8m}$ and $\eta Am=\frac{\tau}{2^8}$ and using $m\geq 2$,
$$20\tau^2A^2+9\eta Am=\frac{20\tau}{2^8m}+\frac{9\tau}{2^8}\leq \frac{10\tau+9\tau}{256}=\frac{19}{256}\,\tau<\frac{\tau}{6},$$
which completes the proof.
\qed
\end{proof}
We are now ready to prove The Euclidean Hosoya Index Tree Problem is NP-hard (\thmref{hardHosoya}).
\begin{proof}
     Set the budgets
   $$L_0=mD+4\tau A+\eta A+\frac{\eta}{8},\hspace{1cm} Z_0=\Aprod\Bigl[1+D\Bigl(m-4\tau A+\tau \bigl(A+\tfrac{1}{2}\bigr)\Bigr)\Bigr].$$
   Both are rational with polynomial many bits, and the point set is constructed in polynomial time. Perturb so that all points are rational.

$(\implies)$ Suppose there is a partition $S$ with $\sigma_S=A$ and consider the induced tree $T(S)$. The Euclidean length is $L(T(S))=mD+4\tau A+\eta A\leq L_0$. Since $T(S)$ is a hub tree with $S_B=S$, \lemref{errorbound} gives
  $$\hosoya(T(S))\leq \Aprod\bigl[1+D(m-4\tau A+\tau A)\bigr]+\Aprod D\frac{\tau}{6}<Z_0,$$
  because $Z_0$ exceeds the first term by $\Aprod D\tau/2$.

    $(\impliedby)$ Let $T$ be a spanning tree with $L(T)\leq L_0$ and $\hosoya(T)\leq Z_0$. We first show that $T$ is a hub tree. 
Call an edge \emph{long} if its length is at least $D_1/2=D\sin(\pi/m)$. By \lemref{separated}, every edge joining two different gadgets, or a gadget to $H$, is long, while every edge inside a gadget has length at most $2\rho<1$. Two vertex-disjoint long edges would form a $2$-matching of weight at least $(D_1/2)^2\geq 4D^2/m^2>4Dm$ because $D>m^3$. 
   On the other hand, since $4\tau A=1/(64Am),$ we have $\Aprod=\prod_{i=1}^m(1+2\tau a_i)\leq \prod_{i=1}^me^{2\tau a_i}=e^{4\tau A}=e^{1/(2^6Am)}<1.01,$ and  $$Z_0\leq \Aprod(1+Dm)\leq 2.02\,Dm<4Dm.$$   Hence the long edges of $T$ pairwise intersect, so all long edges of $T$ contain some vertex $c$.

We show $c=H.$
The $m$ gadgets and $H$ are connected to one another only through long edges, so $T$ has at least $m$ long edges, all with $c$ as a vertex.
Suppose $c\in\Gamma_j$ for some $j$. We prove the following fact: for every point $x\in\R^2$,
\begin{equation}\label{eqn:centerisbest}
     \sum_{k=1}^m|x\alpha_k|\ \geq\ mD .
   \end{equation}
Take $H$ as the origin and write $\alpha_k=Du_k$, where
   $u_k=\bigl(\cos\frac{2\pi k}{m},\sin\frac{2\pi k}{m}\bigr)$ is a unit vector.
   For any vector $v$ and any unit vector $u$ we have $|v|\geq\langle v,u\rangle$, so
   for each $k$,
   $$|x\alpha_k|=|\alpha_k-x|\ \geq\ \langle \alpha_k-x,\,u_k\rangle
     =D\langle u_k,u_k\rangle-\langle x,u_k\rangle=D-\langle x,u_k\rangle .$$
   Summing over $k$ and using $\sum_{k=1}^m u_k=0,$
   $$\sum_{k=1}^m|x\alpha_k|\ \geq\ mD-\Bigl\langle x,\ \sum_{k=1}^mu_k\Bigr\rangle\ =\ mD,$$
   which proves \eqnref{centerisbest}.

Since we assumed $c\in\Gamma_j$, we have $|c\alpha_j|\leq\rho=\max_i(\tau+\eta)a_i$, so \eqnref{centerisbest} gives $\sum_{k\neq j}|c\alpha_k|\geq mD-\rho$. Each cluster $\Gamma_k$ with $k\neq j$ is joined to $c$ by an edge whose far endpoint lies within $\rho$ of $\alpha_k$, hence of length at least $|c\alpha_k|-\rho$, and $H$ is joined to $c$ by an edge of length $|cH|\geq D-\rho$. These $m$ edges are distinct, so
   $$L(T)\ \geq\ (D-\rho)+\sum_{k\neq j}\bigl(|c\alpha_k|-\rho\bigr)\ \geq\ (D-\rho)+(mD-\rho)-(m-1)\rho\ =\ (m+1)(D-\rho).$$
   Since $(m+1)\rho<1<D-1$, this exceeds $mD+1>L_0$, a contradiction. Thus $c=H$. Each gadget is joined to $H$ by exactly one long edge, as two would give $m+1$ edges at $H$ of length at least $D-\rho$ each, so again $L(T)\geq(m+1)(D-\rho)>mD+1>L_0$.

   Every long edge attaches $H$ to some $\alpha_i$. Since each gadget receives exactly one long edge, the three vertices of $\Gamma_i$ are spanned by its internal edges, so the interior of $\Gamma_i$ is one of the three spanning trees of $\{\alpha_i,z_i,v_i\}$ (\figref{configs}), each of internal length at least $2\tau a_i$. Summing over $i$ gives $L(T)\geq mD+4\tau A$, so the available slack is
   $$L_0-(mD+4\tau A)=\eta A+\frac{\eta}{8}\leq 2\eta A=\frac{\tau}{2^7m}<\frac{\tau}{2}.$$
   On the other hand, $\alpha_i$ is the point of $\Gamma_i$ nearest $H$, by at least $\tau a_i/2$. Let $u_i$ be the unit vector along the $i$th ray. Then $\alpha_i-H=Du_i$. Then $|Hz_i|=D+\tau a_i$, and again using $|v|\geq\langle v,u\rangle$ for unit $u$ together with $2\langle p,q\rangle=|p|^2+|q|^2-|p-q|^2$,

 \[
\begin{aligned}
  |Hv_i|
   &\ \geq\ \langle v_i-H,\ u_i\rangle
   &&\text{since $|u_i|=1$}\\[2pt]
   &\ =\ \langle v_i-\alpha_i,\ u_i\rangle+\langle \alpha_i-H,\ u_i\rangle
   &&\text{splitting at $\alpha_i$}\\[2pt]
   &\ =\ D+\frac{|\alpha_iv_i|^{2}+|\alpha_iz_i|^{2}-|z_iv_i|^{2}}{2\tau a_i}
   &&\text{as $\alpha_i-H=Du_i$ and $u_i=\dfrac{z_i-\alpha_i}{\tau a_i}$}\\[2pt]
   &\ =\ D+\frac{(\tau+\eta)^{2}a_i}{2\tau}
   &&\text{substituting the side lengths}\\[2pt]
   &\ \geq\ D+\frac{\tau a_i}{2},
\end{aligned}
\]

   So attaching the long edge of gadget $i$ at $z_i$ or $v_i$ instead of $\alpha_i$ costs at least $\tau a_i/2\geq\tau/2$, which exceeds the slack. Hence every long edge attaches at $\alpha_i$, $T$ is a hub tree, and \eqnref{ABHosoya} and \lemref{errorbound} apply.

    True gadgets save Euclidean length, both false and hybrid have internal length $(2\tau+\eta)a_i$. False gadgets save Hosoya charge.
    Let $S_B$ be the set of true and hybrid gadgets, both have $B_i=1+\tau a_i$. Let $S_L=\{i:\text{gadget $i$ is true}\}$; then $S_L\subseteq S_B$, with $S_B\setminus S_L$ the hybrid gadgets. Since every gadget in $S_L$ has internal length $2\tau a_i$ and every other gadget $(2\tau+\eta)a_i$, the length budget and \eqnref{subtreelength} give
   $$mD+4\tau A+\eta(2A-\sigma_{S_L})\leq L_0=mD+4\tau A+\eta A+\frac{\eta}{8},$$
   so $\sigma_{S_L}\geq A-\frac18$. Since $\sigma_{S_L}$ and $A$ are integers, this forces $\sigma_{S_L}\geq A$.

   The Hosoya budget together with \lemref{errorbound} gives 
   $$\Aprod\bigl[1+D\bigl(m-4\tau A+\tau\sigma_B\bigr)\bigr]-\Aprod D\frac{\tau}{6}
     \ \leq\ \hosoya(T)\ \leq\ Z_0
     =\Aprod\Bigl[1+D\Bigl(m-4\tau A+\tau\bigl(A+\tfrac12\bigr)\Bigr)\Bigr].$$
This simplifies to
   $\sigma_B\ \leq\  A+\frac23 .$
   And, $\sigma_B=\sum_{i\in S_B}a_i$ is a sum of positive integers and $A$ is an integer, so
   $\sigma_B\leq A$.

    Finally, since $S_L\subseteq S_B$ and all $a_i>0$,
   $$A\leq \sigma_{S_L}\leq \sigma_{S_B}\leq A$$
   and $\sigma_{S_L}=A$ and $S_L$ is a solution to the Partition instance.
\qed
\end{proof}

\subsection{Paths and Hosoya}
\label{sec:hosoya-paths}

In \secref{meansubtree} we showed that the $x$-monotone path is a $2$-approximation of
the spanning tree minimizing the mean subtree length. For the Wiener index,
Abu-Affash et al.\ \cite{abu-affash_geometric_2024} prove the two analogous
facts that computing a Hamiltonian path of minimum Wiener index is NP-hard, and
that a minimum-Wiener Hamiltonian path on $P$ can be $\Omega(\sqrt{n})$ times the
Wiener index of the complete Euclidean graph on $P$. In this section we
establish the corresponding results for the Euclidean Hosoya index.

\begin{theorem}[Optimal Path is NP-Hard]\label{thm:path-hardness}
It is NP-hard to compute a Hamiltonian path on a point set $P\subset\R^2$ that minimizes
the Euclidean Hosoya index.
\end{theorem}

\begin{proof}

When every edge has length one, the Euclidean Hosoya index of a Hamiltonian path
on $n$ points equals the unweighted Hosoya index of the path $P_n$, which is the
Fibonacci number $F_{n+1}$ \cite{hosoya_topological_1973}.

Again, we reduce from Hamiltonicity in a grid graph \cite{gridgraphs}, let $G=(P,E)$ be a grid graph,
then $G$ has a Hamiltonian path if and only if there exists a Hamiltonian path
in the complete graph over $P$ of geometric Hosoya index~$F_{n+1}$.
\qed
\end{proof}

A minimum Hosoya Hamiltonian path can be exponentially far from the optimal spanning tree. Consider the $\sqrt{n}\times\sqrt{n}$ unit grid. Every
Hamiltonian path has all edges of length at least one, so
$\hosoya(H)\ge F_{n+1}$, which grows exponentially in $n$. By contrast, the star
$S$ centered at a grid point has $\hosoya(S)=1+L(S)=\Theta(n^{3/2})$, since the
$n$ points lie within distance $O(\sqrt n)$ of the center. Thus the best
Hamiltonian path is larger than the best spanning tree by an exponential factor.

\section{Discussion}

In this paper we studied the problem of computing a spanning tree of a set $P$
of $n$ points in $\R^d$ that minimizes the Euclidean mean subtree length or the Euclidean
Hosoya index.
Several questions remain open.

For mean subtree length, is there a approximation algorithm for points in $\R^2?$  For
the Hosoya index, is computing a spanning tree of minimum Euclidean Hosoya index
NP-hard when the total Euclidean length is not constrained? Our weak NP-hardness
result relies on a joint bound on the index and the length, and leaves this
unconstrained version open. And, which trees \emph{maximize} the indices we
have considered?

\section*{Decleration of A.I. usage} The authors used Claude Fable 5.2 to simplify the proof of \thmref{hardHosoya}  and to assist with editing and presentation. All arguments  verified by the authors, who take responsibility for the contents of the paper.
\bibliography{references}

\end{document}